\documentclass[11pt]{article}
\usepackage[T1]{fontenc}
\usepackage{lmodern}
\pdfoutput=1
\usepackage{amsmath,amssymb,amsthm,mathtools}
\usepackage[a4paper,margin=2.5cm]{geometry}
\usepackage{microtype,needspace}
\usepackage[numbers,sort&compress]{natbib}

\usepackage[hidelinks]{hyperref}
\hypersetup{pdftitle={Model-free fundamental theorems with European and American options},pdfauthor={Beatrice Acciaio, Mathias Beiglb\"ock, Evgeny Kolosov and Gudmund Pammer},pdfsubject={Model-free fundamental theorems with European and American options}}
\hypersetup{pdfkeywords={model-free finance; fundamental theorem of asset pricing; American options; semi-static trading; adapted Wasserstein distance}}
\newtheorem{theorem}{Theorem}[section]
\newtheorem{proposition}[theorem]{Proposition}
\newtheorem{lemma}[theorem]{Lemma}
\theoremstyle{definition}
\newtheorem{definition}[theorem]{Definition}
\theoremstyle{remark}

\numberwithin{equation}{section}
\newcommand{\R}{\mathbb R}
\newcommand{\Rp}{\mathbb R_+}
\newcommand{\E}{\mathbb E}
\newcommand{\PP}{\mathbb P}
\newcommand{\X}{\mathcal X}
\newcommand{\F}{\mathcal F}
\newcommand{\G}{\mathcal G}
\newcommand{\Eu}{\mathcal E}
\newcommand{\Am}{\mathcal A}
\newcommand{\Q}{\mathcal Q}
\newcommand{\Pc}{\mathcal P}
\newcommand{\Sc}{\mathcal S}
\newcommand{\AW}{\mathcal{AW}}
\newcommand{\one}{\mathbf 1}
\newcommand{\eps}{\varepsilon}
\newcommand{\upcl}{\uparrow}
\DeclareMathOperator{\supp}{supp}
\DeclareMathOperator{\Law}{Law}
\title{Model-free fundamental theorems with\\ European and American options}
\author{Beatrice Acciaio\thanks{Department of Mathematics, ETH Z\"urich, Switzerland. \texttt{beatrice.acciaio@math.ethz.ch}}\qquad
Mathias Beiglb\"ock\thanks{Faculty of Mathematics, University of Vienna, Austria. \texttt{mathias.beiglboeck@univie.ac.at}}\qquad
Evgeny Kolosov\thanks{Department of Mathematics, ETH Z\"urich, Switzerland. \texttt{evgeny.kolosov@math.ethz.ch}}\qquad
Gudmund Pammer\thanks{Institute of Statistics, TU Graz, Austria. \texttt{gudmund.pammer@tugraz.at}}}
\date{}

\begin{document}
\maketitle

\begin{abstract}
We establish a model-free fundamental theorem of asset pricing in finite discrete time for arbitrary families of
European and American options with bounded continuous payoffs.
Absence of weak arbitrage is equivalent to the existence of a nonnegative
martingale $S$ on a probability space
$(\Omega,\F,(\F_t),\PP)$ satisfying
\[
 p^e=\E_{\PP}[f^e(S)],
 \qquad
 p^a=\sup_\tau\E_{\PP}[g^a_\tau(S)]
\]
simultaneously for all contracts. Here $f^e$ and $g^a$ denote discounted
payoffs of European and American options, $p^e$ and $p^a$ the respective market prices, and the supremum runs over
admissible stopping times.
We also characterize which stock-price laws
admit an information structure consistent with all quoted European and
American prices.

American option prices depend on both the stock-price law and the
information available for exercise. We therefore work in the
space of filtered processes, which allows both the probability space and
the filtration to vary and makes optimal-stopping values continuous in
the adapted topology. We first treat the case of finitely many
options by a separation argument and then pass to arbitrary families by
compactness in the adapted weak topology.
\end{abstract}

\noindent\textbf{Keywords.} Model-free finance; fundamental theorem of
asset pricing; American options; semi-static trading;
adapted Wasserstein distance.

\section{Introduction}\label{sec:results}

We ask when a given family of European and American option prices can
be realized by a single martingale model. Calibration requires European
prices to equal expectations of the corresponding payoffs and American
prices to equal optimal-stopping values, with the same filtration used
for all exercise decisions.

Fundamental theorems of asset pricing for markets with
European options have been studied extensively, from the classical
setting~\cite{HK,HP,DMW} to nondominated and model-free
frameworks~\cite{BN,ABPS}. For conditions under which European call prices are consistent with an arbitrage-free model, see~\cite{CM,DH,C,CO,CHO,GG}. The literature on American options and
fundamental theorems is much smaller and more
recent~\cite{HN,HNnote,ADOT,CH,HNor,BZ2016,BZ}.
We describe it in more
detail in Section~\ref{sec:comparison}.

For American options, the filtration is an essential part of this
question. Specifically,  Hobson and Neuberger~\cite{HN,HNnote} observed that restricting
martingale models to the stock's natural filtration can lead to a gap
between superhedging costs and model prices.
 In particular, a fundamental theorem relating no-arbitrage to the existence
of calibrated models must therefore allow the information available for
exercise to vary.
A convenient framework for this is the space of filtered
processes developed in~\cite{BBP}, which allows the law of the stock and
the filtration to vary together. It provides the adequate ambient space
for our analysis: in its adapted topology, the prices of European and,
importantly, American options are continuous whenever the payoffs are
bounded and continuous. This is precisely what fails for the usual weak
topology on laws, since optimal-stopping values depend on the
information flow and not only on the law of the stock. Moreover, the set
of nonnegative filtered supermartingales with fixed initial value is
compact. These properties allow us to combine models constructed for
finite submarkets into a model calibrated to an arbitrary family of
contracts.

Our main result, Theorem~\ref{thm:ftap}, is a model-free
fundamental theorem of asset pricing for a nonnegative stock in finite
discrete time and arbitrary families of European and American options
with bounded continuous payoffs. It states that absence of weak arbitrage
is equivalent to the existence of a calibrated martingale model. Weak
arbitrage is defined through the increasing pointwise closure of payoffs
guaranteed by finite semi-static trading strategies
(Definitions~\ref{def:cones} and~\ref{def:arbitrage}). A corresponding
criterion based directly on finite strategies, namely absence of strong
arbitrage, characterizes the existence of calibrated supermartingale
models. In Theorem~\ref{thm:law}, we characterize
which stock-price distributions arise from models calibrated to all quoted
European and American prices.

Next we specify the market data, filtered models and calibration
conditions, followed by trading strategies and the corresponding
arbitrage criteria. We then compare our results with earlier work in
Section~\ref{sec:comparison} and present the proofs in
Sections~\ref{sec:finite}--\ref{sec:weak}.

\subsection{Market data and filtered models}\label{subsec:models}

Fix an integer time horizon $T\ge2$ and an initial stock price
$x_0\ge0$. We write $\X=\Rp^T$ for the space of stock-price
trajectories from date $1$ to $T$, and
$x_{\le t}=(x_1,\ldots,x_t)$.

All prices and payoffs are discounted. For the remainder of the paper,
we subtract each option's time-zero quote from its payoff. Thus prices
do not appear in the notation for trading gains or calibration.
European and American contracts are indexed by arbitrary sets $\Eu$
and $\Am$, either of which may be empty. Their centered payoffs are
$f^e\in C_b(\X)$ for $e\in\Eu$, and
$g^a_{t}\in C_b(\Rp^t)$ for $a\in\Am$ and $1\le t\le m_a$,
where $m_a\in\{1,\ldots,T\}$ is the  maturity of contract $a$.

\begin{definition}[Filtered models and calibration]\label{def:model}
A filtered model $\mathbb X=(\Omega,\F,(\F_t)_{t=0}^T,\PP,X)$
consists of a filtered probability space
$(\Omega,\F,(\F_t)_{t=0}^T,\PP)$ with $\F_0$ trivial, and an
adapted nonnegative stock-price process $X=(X_t)_{t=0}^T$ with
$X_0=x_0$. The \emph{law} of the model is
$\Law_{\PP}(X_1,\ldots,X_T)$.
Let $\mathcal T_a(\mathbb X)$ be the set of $(\F_t)$-stopping times with
values in $\{1,\ldots,m_a\}$. The value of the American contract $a$ is
\begin{align}
 V^a(\mathbb X)
   =\sup_{\tau\in\mathcal T_a(\mathbb X)}
       \E_{\PP}[g^a_{\tau}(X_{\le\tau})]. \label{eq:american-value}
\end{align}
The model is \emph{calibrated} to the given European and American
options if
\begin{equation}\label{eq:calibration}
 \E_{\PP}[f^e(X)]=0 \quad \text{for all }e\in\Eu,\quad \text{and}\quad
 V^a(\mathbb X)=0 \quad \text{for all }a\in\Am.
\end{equation}
It is a \emph{martingale} or \emph{supermartingale model} when $X$ has the
corresponding property with respect to $(\F_t)$ and $\PP$.
\end{definition}
Since exercise of $a$ is restricted to dates $1,\ldots,m_a$, requiring
$\F_0$ to be trivial is without loss of generality. Indeed, replacing
$\F_0$ by the trivial sigma-field preserves all exercise opportunities
and the martingale or supermartingale property when $X_0=x_0$.

\subsection{Contracts and strategies}
We allow American positions to be exercised in fractions. For contract
$a$, let $\Q^a$ denote the set of exercise vectors and $\Gamma^a(x,q)$
the payoff obtained along the stock-price path $x$ when exercise follows $q$:
\begin{equation} \label{eq:fractions}
 \Q^a=\Bigl\{q\in[0,1]^{m_a}:\sum_{t=1}^{m_a}q_t=1\Bigr\},\qquad
 \Gamma^a(x,q)=\sum_{t=1}^{m_a}q_tg^a_{t}(x_{\le t}).
\end{equation}
Here $q_t$ is the fraction of the initial position exercised at date
$t$. Since the fractions sum to one, the entire position
is exercised by maturity.

A finite static portfolio consists of finitely supported families
$u=(u_e)_{e\in\Eu}\in\R^{\Eu}$ and
$b=(b_a)_{a\in\Am},s=(s_a)_{a\in\Am}\in\Rp^{\Am}$.
We write $\supp u=\{e\in\Eu:u_e\ne0\}$, and similarly for
$b$ and $s$. Here $u_e$ is the signed position in European contract $e$, while $b_a$ and
$s_a$ are the quantities of American contract $a$ bought and sold,
respectively. We record bought and sold positions separately, since
they may be exercised differently even when their quantities agree.
The holder of each American contract sold by the trader decides
how it is exercised. We collect these decisions in
$q^-=(q^-_a)_{a:s_a>0}\in\Q_s:=\prod_{a:s_a>0}\Q^a$.

The exercise information available through date $t$ takes values in
\begin{equation}\label{eq:exercise-history}
\Q_{s,\le t}=\prod_{a:s_a>0}\Q^a_{\le t},\quad \text{where}\quad
 \Q^a_{\le t}
   =\bigl\{(q_1,\ldots,q_{t\wedge m_a}):q\in\Q^a\bigr\}.
\end{equation}

Write $q^-_{\le t}$ for the corresponding restriction of $q^-$.
At each date $t=1,\ldots,T$, the trader observes $x_{\le t}$ and all
exercise fractions for sold options through $t$ before choosing exercise fractions
for bought options and, when $t<T$, the stock holding for the next
period.  For example, the trader may buy and sell equal quantities of the same American option and exercise the bought position in the same fractions as the counterparty exercises the sold position. The two payoffs then cancel.

\begin{definition}[Finite strategies]\label{def:strategy}
A finite strategy $\theta=(u,b,s,q^+,\Delta)$ consists of a finite
static portfolio $(u,b,s)$ as above, Borel exercise rules
$q^+_{a,t}:\Rp^t\times\Q_{s,\le t}\to[0,1]$ for bought American
options $a\in\supp b$ and $1\le t\le m_a$, a constant initial
stock holding $\Delta_0\in\R$, and bounded Borel stock holdings
$\Delta_t:\Rp^t\times\Q_{s,\le t}\to\R$ for $1\le t<T$.
For each bought contract, the exercise rules satisfy
\begin{align}
 \sum_{t=1}^{m_a}q^+_{a,t}(x_{\le t},q^-_{\le t})=1
 \qquad\text{for every }(x,q^-)\in\X\times\Q_s.
 \label{eq:admissible-exercise}
\end{align}
The holding $\Delta_t$ is kept from date $t$ to date $t+1$ and may
have either sign. Thus all decisions at date $t$ depend only on the
stock prices $x_{\le t}$ and on the exercise $q^-_{\le t}$ of the sold
options observed up to date $t$.
\end{definition}

Write $(\Delta\cdot x)_T
=\sum_{t=0}^{T-1}\Delta_t(x_{\le t},q^-_{\le t})(x_{t+1}-x_t)$.
The gain associated with the strategy $\theta$ is
\begin{align}
 G^\theta(x,q^-)
   &=(\Delta\cdot x)_T+\sum_{e\in\Eu}u_ef^e(x)
     +\sum_{a\in\Am}b_a\Gamma^a\bigl(x,q_a^+(x,q^-)\bigr)
     -\sum_{a\in\Am}s_a\Gamma^a(x,q_a^-). \label{eq:gain}
\end{align}
The gain thus consists of gains from trading dynamically in the stock
and statically in the options: European options are bought or sold and
held until maturity, American options are bought or sold and held until
they are exercised.
The sums contain only the finitely many contracts with nonzero positions,
and
$q_a^+(x,q^-)=\bigl(q^+_{a,t}(x_{\le t},q^-_{\le t})\bigr)_{t=1}^{m_a}\in\Q^a$
is the exercise vector of the bought contract $a$.
For each stock-price path $x$, the robust gain is the infimum of the
trader's gain over all exercise choices for the American options sold:
\begin{align}
 \underline G^\theta(x)&=\inf_{q^-\in\Q_s}G^\theta(x,q^-).
  \label{eq:robust-gain}
\end{align}
Set $L(x)=1+\sum_{t=1}^T x_t$. Since the maps $\Delta_t$ and the option payoffs are bounded, $|G^\theta(x,q^-)|\le C_\theta L(x)$ for a constant
$C_\theta$. In particular, the robust gain is finite on every path.

\subsection{Arbitrage and the main results}
As a preparation for the definition of arbitrage
and our main results, we define the superhedging cone and its
increasing closure.
\begin{definition}[Superhedging and increasing closure]\label{def:cones}
Write
\[
 C_L=\{F\in C(\X):\|F\|_L:=\sup_x|F(x)|/L(x)<\infty\}.
\]
The finite superhedging cone and its lower-bounded part are, respectively, given by
\begin{align}
 \G&=\{F\in C_L:F\le\underline G^\theta
                         \text{ for some finite strategy }\theta\},
 &\G_b&=\{F\in\G:\inf_{\X}F>-\infty\}.
 \label{eq:cone}
\end{align}
A set $A\subset C_L$ is increasingly closed if
$F_n\in A$ and $F_n\uparrow F\in C_L$ imply $F\in A$.
The increasing closure of $\G$ is denoted by
\begin{align}
 \G^{\upcl}
   =\bigcap\{A\subset C_L:\G\subset A,
                         \ A\text{ is increasingly closed}\},
 \label{eq:increasing-closure}
\end{align}
i.e., the smallest increasingly closed subset of $C_L$ containing $\G$.
\end{definition}

For a function $F\in C_L$, being an element of $\G$ means that a finite
strategy guarantees at least $F(x)$ on every stock path $x$, for every
exercise choice of the sold options. We require elements of $\G$ to be
continuous, but not the robust gains $\underline G^\theta$ themselves,
which may be discontinuous since the trading rules are only Borel. The
increasing closure $\G^{\upcl}$ may be larger than the set of pointwise
limits of increasing sequences in $\G$, since taking such limits may have
to be repeated. Throughout, inequalities between functions on $\X$ hold
pointwise on all of $\X$, not only almost surely.

\begin{definition}[Arbitrage]\label{def:arbitrage}
Write $C_L^{>0}=\{F\in C_L:F(x)>0\text{ for all }x\in\X\}$. We say that there is
\begin{itemize}
 \item \emph{Strong Arbitrage} if $\G\cap C_L^{>0}\ne\varnothing$,
 \item \emph{Weak Arbitrage} if $\G^{\upcl}\cap C_L^{>0}\ne\varnothing$.
\end{itemize}
Their absence is denoted by NSA and NWA, respectively.
\end{definition}

In our main result we provide a robust fundamental theorem of asset
pricing for American and European option prices. We provide the proof in Sections~\ref{sec:compactness} and~\ref{sec:weak}.

\begin{theorem}\label{thm:ftap}
The following equivalences hold:
\begin{itemize}
 \item NSA $\iff$ there exists a calibrated supermartingale model.
 \item NWA $\iff$ there exists a calibrated martingale model.
\end{itemize}
\end{theorem}
The distinction between martingales and supermartingales
comes from the fact that stock prices may be unbounded.
 No finite strategy with a short position in the stock can guarantee a strictly positive payoff on every path. This is the reason why NSA goes together with the supermartingale property.
Under NSA alone a calibrated
martingale model need not exist; see the example at the end of
Section~\ref{sec:weak}.

In the next theorem, we characterize the laws
of calibrated models. The filtration remains part of the model to be
constructed, while the stock-price law is prescribed. The proof is postponed to Section~ \ref{sec:weak}. Let $\Pc_1(\X)$ be the set of probability measures integrating $L$, and
write $\pi(F)=\int F\,d\pi$.

\begin{theorem}\label{thm:law}
For every $\pi\in\Pc_1(\X)$, the following equivalences hold:
\begin{align}
 \pi\text{ is the law of a calibrated supermartingale model}
   &\;\Longleftrightarrow\;
      \pi(F)\le0\quad\text{for all }F\in\G_b, \label{eq:super-law}\\
 \pi\text{ is the law of a calibrated martingale model}
   &\;\Longleftrightarrow\;
      \pi(F)\le0\quad\text{for all }F\in\G. \label{eq:mart-law}
\end{align}
\end{theorem}
\noindent Consequently, the two no-arbitrage conditions in Theorem~\ref{thm:ftap}
are also equivalent to the existence of a measure satisfying the
respective integral condition in Theorem~\ref{thm:law}.

Theorems~\ref{thm:ftap} and~\ref{thm:law} apply in particular to markets with European and American puts.
Suppose that for a strike $k\ge0$ European puts with
maturity $i$ are quoted at $p_E^i(k)$ and American puts with maturity
$j$ at $p_A^j(k)$. With a deterministic positive numeraire $B$, $B_0=1$,
and stock prices discounted by $B$, the contracts $e=(i,k)$ and
$a=(j,k)$, with $m_a=j$, have the centered discounted payoffs
\begin{align}
 f^{(i,k)}(x)&=(k/B_i-x_i)_+-p_E^i(k),
 &g^{(j,k)}_t(x_{\le t})&=(k/B_t-x_t)_+-p_A^j(k).
 \label{eq:puts}
\end{align}

The results given in this article are concerned with the theoretical foundations for no-arbitrage pricing in the presence of American options.
In a companion paper~\cite{ABKP2}, we give a criterion for joint calibration to European and American puts when both are traded at all strikes. We also relate this calibration problem to the biased convex order introduced in~\cite{ABKP}.

\section{Comparison with earlier results}\label{sec:comparison}

On a fixed filtered probability space, the fundamental theorem of asset
pricing in finite discrete time is classical~\cite{HK,HP}; see Dalang, Morton and
Willinger~\cite{DMW}. With finitely
many statically traded European options, no-arbitrage is equivalent to
the existence of an equivalent martingale measure reproducing their
quoted prices. This follows from the characterization of arbitrage-free
prices of European claims as expectations under equivalent martingale
measures; see F\"ollmer and Schied~\cite[Section~5.3]{FS}.

A milestone result in a nondominated setting is the fundamental theorem of
Bouchard and Nutz~\cite{BN} for markets with finitely many statically traded European options. Their no-arbitrage condition is formulated quasi-surely, i.e.\
almost surely under every prior in a given family $\mathcal P$. It is
equivalent to the existence, for every $P\in\mathcal P$, of a calibrated
martingale measure $Q$ with $P\ll Q\ll P'$ for some $P'\in\mathcal P$. For model-free and pathwise versions of the fundamental theorem with statically traded European options, see~\cite{ABPS,BFHMO,CKT,FH,OW}.

The corresponding no-arbitrage results for American options are much more recent.
Hobson and Neuberger~\cite{HN,HNnote} establish pricing--hedging
duality for a single American claim given European call prices.
Their analysis starts on a finite space--time lattice, with extensions
to unbounded stock prices and continuous exercise times under additional
payoff assumptions. Their result identifies the supremum of model prices
for that claim. As in the present paper, the filtration is part of the
model: this supremum runs over all filtered probability spaces carrying a
martingale consistent with the call prices, not only over the natural
filtration of the stock.
In Theorems~\ref{thm:ftap} and~\ref{thm:law}, we characterize when one filtered
model simultaneously reproduces the quoted prices for a family of
European and American options.

Aksamit, Deng, Ob{\l}\'oj and Tan~\cite{ADOT} observed that
pricing--hedging duality for American options can fail, and recovered it
by passing to an enlarged space on which American options become European
options, or to fictitious market extensions in which all assets are
traded dynamically. They price a single American option under European
calibration constraints.
They do not consider simultaneous calibration to several
given American option prices. Related American hedging results under
European calibration are obtained by Bayraktar, Huang and Zhou~\cite{BHZ}
and Bayraktar and Zhou~\cite{BZ2017}.

Cox and Hoeggerl~\cite{CH} give explicit (necessary) no-arbitrage conditions for
\emph{European and American puts with one common maturity}.
For finite families of such quotes whose piecewise linear interpolants
satisfy their conditions, they construct a martingale model reproducing
the European expectations and the American optimal-stopping values
simultaneously.
Hobson and Norgilas~\cite{HNor} construct an extremal model and a
matching superhedge for one American put exercisable at two dates, given
the European put curves at those dates, when the first marginal is
atomless.

The first general fundamental theorems for semi-static markets with
several traded American options were established by Bayraktar and
Zhou~\cite{BZ2016,BZ}. Their results cover markets with a fixed reference probability
as well as nondominated model uncertainty, including model-free special
cases. Their earlier work~\cite{BZ2016} treats finite European and American
families with American options available only for purchase.
In their subsequent work~\cite{BZ}, they also permit short positions in American
options by enlarging the space with coordinates for the exercise times of the sold options. They use strict no-arbitrage:
no-arbitrage survives a uniform favourable perturbation of the quotes.
For the following comparison, use uncentred payoffs $F^i$ for European options
bought at $\alpha_i$, $G^j$ for American options bought at $\beta_j$, and
$H^k$ for American options sold at $\gamma_k$. Under
\cite[Assumption~3.1]{BZ}, including weak compactness of
the martingale measures satisfying the European quote constraints,
they prove that strict no-arbitrage is
equivalent to the existence of $\varepsilon>0$ such that every enlarged
prior $\mathbb P\in\overline{\mathcal P}$ admits a martingale measure
$\mathbb Q$ with $\mathbb P\ll\mathbb Q\ll\mathbb P'$ for some
$\mathbb P'\in\overline{\mathcal P}$, satisfying
\begin{equation}\label{eq:bz-calibration}
 \E_{\mathbb Q}[F^i]\le\alpha_i-\varepsilon,\quad
 \sup_\tau\E_{\mathbb Q}[G^j_\tau]\le\beta_j-\varepsilon,\quad
 \E_{\mathbb Q}[H^k_{\theta_k}]\ge\gamma_k+\varepsilon.
\end{equation}
Here $\overline{\mathcal P}$ is the family of priors on this enlarged
space, $\theta_k$ is the exercise time of the $k$-th sold option, which
is one of the added coordinates, and $\tau$ ranges over stopping times of
the enlarged filtration. For one American payoff $A$ bought at ask price
$p^{\mathrm{ask}}$ and sold at bid price $p^{\mathrm{bid}}$, these imply
\begin{equation}\label{eq:bz-bid-ask}
 p^{\mathrm{bid}}+\varepsilon
 \le \E_{\mathbb Q}[A_\theta]
 \le \sup_\tau\E_{\mathbb Q}[A_\tau]
 \le p^{\mathrm{ask}}-\varepsilon.
\end{equation}
Thus $\varepsilon>0$ is a safety margin: the model values must lie
strictly inside the bid--ask spread. In particular, the case
$p^{\mathrm{bid}}=p^{\mathrm{ask}}$ of exact calibration, which is the
case treated here, is excluded.

\section{Finite markets}\label{sec:finite}

In this section we first show that the law of every calibrated
(super)martingale model is a separating measure for the corresponding
superhedging cone (Lemma~\ref{lem:necessity}). We then construct, under
NSA, a calibrated supermartingale model for every finite submarket
(Lemma~\ref{lem:identification} and
Proposition~\ref{prop:finite-existence}); the passage to arbitrary
families of contracts follows in Section~\ref{sec:compactness}.

In the separation argument below, we use the cone structure of gains from finite strategies. We first define the sum of two finite strategies
so that their gains add for each stock path and exercise of the sold contracts. We sum their static portfolios and stock positions.
We apply each strategy's rules using the same stock prices and only the exercise fractions for the contracts sold in that strategy.
If $b_a^1+b_a^2>0$, the trader exercises
$b_a^1$ units according to the first rule and $b_a^2$ units according to
the second, with fractions
$(b_a^1q_a^{+,1}+b_a^2q_a^{+,2})/(b_a^1+b_a^2)$ for the combined position. For every path and every
choice of exercise fractions for the sold options, the gain of the sum is then the sum of the two gains, so
its robust gain dominates the sum of the two robust gains. For $\lambda>0$, we multiply all positions by $\lambda$ and keep the exercise rules. The zero strategy has gain zero. Consequently,
$\G$ is a downward-closed convex cone.

The trader can base decisions on the observed exercise of a contract
$a$ even if $s_a=0$ in the original strategy. To do this, the trader buys
and sells one additional unit of $a$ and exercises the bought unit
exactly as the counterparty exercises the sold one. The two added units are exercised in the same fractions, so their payoffs cancel in the gain. Formally, to make the exercise of
contract $a$ available,
add one bought and one sold unit, and copy the exercise of the added
sold unit into the added bought unit. If $b_a>0$, the trader exercises the original $b_a$ units according to the
old rule. For the added unit, the trader copies the fractions chosen by
the counterparty for the entire sold position. In terms of fractions of the whole bought position, this
means:
\begin{align}
 \widetilde b_a&=b_a+1,
 &\widetilde s_a&=s_a+1,
 &\widetilde q^+_{a,t}
   &=\frac{b_aq^+_{a,t}+q^-_{a,t}}{b_a+1}.
 \label{eq:copying-exercise}
\end{align}
The fractions of the resulting
rule are nonnegative and sum to one. By linearity of $\Gamma^a(x,\cdot)$, we have
\begin{align}
 (b_a+1)\Gamma^a(x,\widetilde q_a^+)
   -(s_a+1)\Gamma^a(x,q_a^-)
   =b_a\Gamma^a(x,q_a^+)-s_a\Gamma^a(x,q_a^-).
 \label{eq:copying-gain}
\end{align}
Thus the gain is unchanged, for every stock path and every exercise of
the sold contracts. The copying
rule is admissible because at date $t$ the trader observes the exercise fractions for the sold options before choosing those for the bought options. By repeating the construction, we can make any finite collection of exercise coordinates available to the trader. If the
original rules are continuous, so are the rules obtained by adding
strategies or by copying exercise. In particular, decision rules using these
additional observations can be implemented by finite strategies without
adding any other gain.

A probability measure $\pi$ is called a \emph{separating measure for $A$}
if every $F\in A$ is $\pi$-integrable and
\[
 \int F\,d\pi\le0\qquad\text{for all }F\in A.
\]

\begin{lemma}\label{lem:necessity}
The law of every calibrated supermartingale model is a separating
measure for $\G_b$. The law of every calibrated martingale model is a
separating measure for $\G$.
\end{lemma}
\begin{proof}
We first describe the strategy of the proof. Let
$\mathbb X=(\Omega,\F,(\F_t),\PP,X)$ be a calibrated model with
stock-price law $\pi$, and fix $F\in\G_b$ in the supermartingale case
and $F\in\G$ in the martingale case. Choose a finite strategy $\theta$
with $F\le\underline G^\theta$. We will let the sold options be
exercised at stopping times for which the expected gain of $\theta$ is
nonpositive. Since the gain dominates $F$ for every exercise of the sold options, we obtain $\pi(F)\le0$ in both cases.

We now carry out the proof. In the supermartingale case, we
first show that the stock holdings of $\theta$ are nonnegative. Here $F$
is bounded below, so the gain of $\theta$ has a common lower bound on $\X\times\Q_s$.
Suppose that $\Delta_t<0$ for some stock prices
$x_{\le t}$ and some exercise $q^-_{\le t}$ of the sold options up to
date $t$. Fix these, extend $q^-_{\le t}$ arbitrarily to some
$q^-\in\Q_s$, and set all subsequent stock prices equal to some positive constant $R$.
That is, we evaluate the gain along the path
$x^R=(x_1,\ldots,x_t,R,\ldots,R)\in\X$, which agrees with the fixed
prices up to date $t$ and stays at the level $R>0$ afterwards. In particular, the same lower bound holds for every $(x^R,q^-)$ with $R>0$.
The stock gain up to date $t$ is fixed, the next stock gain is
$\Delta_t(R-x_t)$, and all later stock increments vanish. The option
gains are bounded uniformly in $R$, since only finitely many bounded
payoffs are traded. Thus the total gain tends to $-\infty$ as
$R\uparrow\infty$, contradicting the lower bound. By the same argument at $t=0$, we obtain $\Delta_0\ge0$.

We now choose exercise times for the sold options; the
construction applies to both types of model. For each $a\in\supp s$,
let $Z^a$ be the Snell envelope of the bounded reward process
$\bigl(g^a_t(X_{\le t})\bigr)_{t=1}^{m_a}$ with respect to $(\F_t)$, and let
$\tau_a=\min\{t:Z^a_t=g^a_t(X_{\le t})\}$ be the first time at which it
meets the reward; see, e.g., \cite[Chapter~6]{FS}. Then $\tau_a$ is
optimal, and by calibration we have
$\E_{\PP}[g^a_{\tau_a}(X_{\le\tau_a})]=V^a(\mathbb X)=0$. Exercise each
sold contract at its stopping time $\tau_a$.
Set $q^-_{a,t}=\one_{\{\tau_a=t\}}$. Since each $\tau_a$ is a stopping time,
$(X_{\le t},q^-_{\le t})$ is $\F_t$-measurable. The strategy rules are Borel,
so the resulting stock holding $\Delta_t$ is $\F_t$-measurable for $1\le t<T$.
The same holds for the exercise fractions of each bought option $a$ for $1\le t\le m_a$.

We now show that the bought American options have nonpositive expected gain.
Let $q=(q_t)_{t=1}^{m_a}$ be any exercise vector for contract $a$ such that
each $q_t$ is $\F_t$-measurable. For $u\in(0,1)$, set
$\tau_u=\min\{t:\sum_{r\le t}q_r\ge u\}$. Each $\tau_u$ is a stopping
time with values in $\{1,\ldots,m_a\}$, and
$\mathrm{Leb}\{u:\tau_u=t\}=q_t$ for every outcome. Hence, by Fubini's
theorem,
\begin{align}
 \E_{\PP}\Bigl[\sum_{t=1}^{m_a}q_tg^a_t(X_{\le t})\Bigr]
   =\int_0^1\E_{\PP}\bigl[g^a_{\tau_u}(X_{\le\tau_u})\bigr]\,du
   \le V^a(\mathbb X),
 \label{eq:threshold-exercise}
\end{align}
and $V^a(\mathbb X)=0$ by calibration.
The sold American positions, exercised at $\tau_a$, and the European
positions have expected gain zero by calibration.

We can now combine the stock and option gains. All gains are
integrable, since the stock holdings and option payoffs are bounded
and the stock is integrable. In the supermartingale case, the stock positions
are nonnegative by the pathwise argument above and the conditional
expected stock increments are nonpositive. In the martingale case, these conditional expected increments are zero. In both
cases,
\begin{align}
 \E_{\PP}G^\theta(X,q^-)
 &\le\sum_{t=0}^{T-1}
   \E_{\PP}\bigl[\Delta_t
       \bigl(\E_{\PP}[X_{t+1}\mid\F_t]-X_t\bigr)\bigr]
 \le0.
 \label{eq:expected-gain}
\end{align}
Finally, $F\in C_L$ is integrable under $\pi$. Taking expectations in
$F(X)\le G^\theta(X,q^-)$
and using \eqref{eq:expected-gain}, we obtain $\pi(F)\le0$.
\end{proof}

We now construct, under NSA, calibrated supermartingale models for
finite submarkets by a compactness argument
(Proposition~\ref{prop:finite-existence}), which requires a uniform
bound on $\E_{\PP}L$. To obtain this bound, we buy $T$ shares at time $0$ and sell one at each date $1,\ldots,T$. Thus we hold $T-t$ shares from time $t$ to $t+1$, and with $c=1+Tx_0$ the gain is
\begin{align}
 D(x)=\sum_{s=1}^T(x_s-x_0)=\sum_{t=0}^{T-1}(T-t)(x_{t+1}-x_t)=L(x)-c .
 \label{eq:coercive-gain}
\end{align}
Thus $D,-D\in\G$, $D\ge-Tx_0$, and $D$ has compact sublevel sets.
Since $D=L-c$,
$\E_{\PP}D\le\eps$ implies $\E_{\PP}L\le c+\eps$.

For the remainder of this section, fix finite subsets
$E_0\subset\Eu$ and $A_0\subset\Am$. Put
$\Q_0=\prod_{a\in A_0}\Q^a$ and $\Omega_0=\X\times \Q_0$.
Write $X_t(x,q)=x_t$ and $Q_{a,r}(x,q)=q_{a,r}$ for the coordinate
maps, and put $Q^a=(Q_{a,r})_{r=1}^{m_a}$. Thus $Q^a$ is a random
exercise vector with values in the simplex $\Q^a$. Use the filtration
\begin{align}
 \F_t^0=\sigma\bigl(X_r:1\le r\le t;\,
           Q_{a,r}:a\in A_0,\ 1\le r\le t\wedge m_a\bigr),
 \qquad \F_0^0=\{\varnothing,\Omega_0\}. \label{eq:finite-filtration}
\end{align}
Write $\Q_{0,\le t}=\prod_{a\in A_0}\Q^a_{\le t}$ and let
\begin{align*}
 \mathcal H=\Bigl\{G^\theta:\ &\theta\text{ finite strategy in }E_0,A_0
   \text{ with rules } q^+_{a,t},\Delta_t\text{ continuous on }
   \Rp^t\times \Q_{0,\le t},\\
 &\inf_{\Omega_0}G^\theta>-\infty\Bigr\},
\end{align*}
where $G^\theta$ is regarded as a function on $\Omega_0=\X\times \Q_0$.
By \eqref{eq:copying-exercise}--\eqref{eq:copying-gain}, rules may
depend on all exercise coordinates in $\Q_{0,\le t}$. Thus $\mathcal H$
is a convex cone of continuous functions of at most linear growth, and
$D\in\mathcal H$.
We use only continuous rules and gains bounded below because then
$\PP\mapsto\E_{\PP}H$ is lower semicontinuous under weak convergence, so
the inequalities $\E_{\PP}H\le0$ are preserved in the limit
(Proposition~\ref{prop:finite-existence}). In
Lemma~\ref{lem:identification} we approximate measurable rules by
continuous ones, so that we can use these inequalities to obtain the
supermartingale property and calibration with respect to $(\F_t^0)$.

\begin{lemma}\label{lem:identification}
Let $\PP$ be a probability on $\Omega_0$ satisfying $\E_{\PP}L<\infty$ and
\begin{align}
 \E_{\PP}H\le0\qquad\text{for all }H\in\mathcal H. \label{eq:joint-tests}
\end{align}
Then $X$ is an $(\F_t^0)$-supermartingale under $\PP$, and the model is calibrated to
$E_0$ and $A_0$.
\end{lemma}
\begin{proof}
Fix $\PP$ as in the lemma. We call the elements of $\mathcal H$ tests;
by assumption, $\E_{\PP}H\le0$ for every test $H$. By
\eqref{eq:finite-filtration}, the $\F^0_t$-measurable random variables
are exactly those of the form $h(X_{\le t},Q_{\le t})$ with $h$ Borel on
$\Rp^t\times\Q_{0,\le t}$, where $Q_{\le t}=(Q_{a,r})_{a\in A_0,\,r\le
t\wedge m_a}$.

\emph{Supermartingale property.} If we hold one share from $0$ to $1$, the gain is $x_1-x_0\in\mathcal H$, hence $\E_{\PP}X_1\le x_0$. For $1\le t<T$
and a bounded continuous $h\ge0$ on $\Rp^t\times\Q_{0,\le t}$, we hold
$\Delta_t=h(x_{\le t},q_{\le t})/(1+x_t)$
shares only from $t$ to $t+1$. The gain is
\begin{align*}
 H(x,q)=h(x_{\le t},q_{\le t})\,\frac{x_{t+1}-x_t}{1+x_t}
   \ \ge\ -\|h\|_\infty .
\end{align*}
As in \eqref{eq:copying-exercise}--\eqref{eq:copying-gain}, we can make $\Delta_t$ depend on $q_{\le t}$ by adding bought and sold positions whose payoffs cancel. Hence $H$ is a test and
\begin{align*}
 \E_{\PP}\Bigl[h(X_{\le t},Q_{\le t})\,
   \frac{X_{t+1}-X_t}{1+X_t}\Bigr]\le0 .
\end{align*}
Let $\nu_t(B)=\E_{\PP}[\one_B\,|X_{t+1}-X_t|/(1+X_t)]$ for
$B\in\F^0_t$; this is a finite Borel measure on $\Rp^t\times\Q_{0,\le t}$
since $\E_{\PP}L<\infty$. Bounded continuous functions are dense in
$L^1(\nu_t)$, and truncating at $0$ and $\|h\|_\infty$ preserves the
bounds, so the last inequality holds for every bounded Borel $h\ge0$.
Hence $\E_{\PP}[X_{t+1}-X_t\mid\F_t^0]\le0$.

\emph{Calibration.} Buying and selling a unit of contract $e$
give the tests $f^e(X)$ and $-f^e(X)$ in $\mathcal H$.
Their expectations are therefore both nonpositive, so
$\E_{\PP}f^e(X)=0$ for every $e\in E_0$.

Fix an American contract $a\in A_0$, and write $\mathcal T_a$ for
the set of $(\F_t^0)$-stopping times with values in $\{1,\ldots,m_a\}$.
We prove that its optimal-stopping value is zero by establishing both
inequalities.
The gain from selling one unit of $a$ is
$-\Gamma^a(X,Q^a)\in\mathcal H$,
which therefore has nonpositive expectation.
The coordinate fractions are adapted, so
the second inequality below follows from \eqref{eq:threshold-exercise}:
\begin{align}
 0\le \E_{\PP}\Gamma^a(X,Q^a)
   \le\sup_{\tau\in\mathcal T_a}\E_{\PP}g^a_{\tau}(X_{\le\tau}).
 \label{eq:american-lower}
\end{align}
For the upper bound, we must show that every stopping time has
nonpositive expected reward. Fix $\tau\in\mathcal T_a$ and write
$m=m_a$. A stopping rule need not be continuous, whereas the strategies defining $\mathcal H$ have continuous decision rules. We therefore
approximate its exercise fractions by continuous admissible rules.
For $t<m$, approximate $\one_{\{\tau=t\}}$ in $L^1(\PP)$ by
continuous functions $r_t^n=r_t^n(X_{\le t},Q_{\le t})\in[0,1]$. Exercise this fraction
of the remaining position, and all that remains at maturity:
\begin{align}
 q_t^n&=r_t^n\prod_{s<t}(1-r_s^n) \quad\text{for all }t<m,
 &q_m^n&=\prod_{s<m}(1-r_s^n). \label{eq:residual-exercise}
\end{align}
The fractions in \eqref{eq:residual-exercise} sum to one on every
history. Applying the inequality
$\bigl|\prod_su_s-\prod_sv_s\bigr|\le\sum_s|u_s-v_s|$, for
$u_s,v_s\in[0,1]$, yields $q_t^n\to\one_{\{\tau=t\}}$
in $L^1(\PP)$, also at maturity. The limiting products equal the
stopping-time fractions because the events $\{\tau=s\}$, $s=1,\ldots,m$, partition $\Omega_0$. When $m=1$, the rule is simply $q_1^n=1$.

The approximating rules may use exercise observations from other
contracts, or from contract $a$ itself. For each such contract, buy and sell one additional unit
and copy the counterparty's exercise fractions as in
\eqref{eq:copying-exercise}. Their additional gains cancel, leaving exactly
$\Gamma^a(X,q^n)$. This is therefore a test in $\mathcal H$, with
nonpositive expectation. Since the rewards are bounded,
\begin{align}
 \E_{\PP}g^a_{\tau}(X_{\le\tau})
    =\lim_n \E_{\PP}\sum_{t=1}^m q_t^ng^a_{t}(X_{\le t})\le0.
 \label{eq:american-upper}
\end{align}
Taking the supremum over $\tau$ in \eqref{eq:american-upper}, we have
$V^a\le0$, so $V^a=0$ by \eqref{eq:american-lower}.
Since $a\in A_0$ was arbitrary, this completes American calibration
and the proof.
\end{proof}

\Needspace{5\baselineskip}
\begin{proposition}\label{prop:finite-existence}
Under NSA, every finite submarket has a calibrated supermartingale model.
\end{proposition}
\begin{proof}
Fix the finite submarket $E_0,A_0$. By
Lemma~\ref{lem:identification}, it suffices to find $\PP\in\Pc(\Omega_0)$
with $\E_{\PP}L<\infty$ and $\E_{\PP}H\le0$ for all $H\in\mathcal H$. We
show that the closed sets
$K_{H,\eps}=\{\PP:\E_{\PP}L\le c+1,\ \E_{\PP}H\le\eps\}$,
$H\in\mathcal H$, $\eps>0$, have the finite intersection property and
lie in a weakly compact set; any $\PP\in\bigcap_{H,\eps}K_{H,\eps}$ then
has the required properties.

Let $K=\{\PP\in\Pc(\Omega_0):\E_{\PP}L\le c+1\}$. Since
$\PP(L>R)\le(c+1)/R$ for $\PP\in K$ and $\{L\le R\}$ is compact, $K$ is
tight; since $L$ is continuous and bounded below,
$\PP\mapsto\E_{\PP}L$ is weakly lower semicontinuous, so $K$ is closed.
Hence $K$ is weakly compact. For the same reason,
$\PP\mapsto\E_{\PP}H$ is weakly lower semicontinuous for every
$H\in\mathcal H$, so $K_{H,\eps}=\{\PP\in K:\E_{\PP}H\le\eps\}$ is
closed for every $\eps>0$.

Let $H_1,\ldots,H_n\in\mathcal H$ and
$\eps_1,\ldots,\eps_n>0$. Put $H_0=D$ and
$\eps=\min\{1,\eps_1,\ldots,\eps_n\}$. Then there is a finitely
supported $\PP$ with
\begin{align*}
 \E_{\PP}H_r<\eps\qquad\text{for } r=0,\ldots,n.
\end{align*}
Indeed, the set of vectors $(\E_{\PP}H_0,\ldots,\E_{\PP}H_n)$, $\PP$
finitely supported, is the convex hull
$C=\mathrm{conv}\{(H_0(z),\ldots,H_n(z)):z\in\Omega_0\}\subset\R^{n+1}$.
Now suppose $C\cap(-\infty,\eps)^{n+1}=\varnothing$. Separating these two
convex sets yields $\lambda\in\R^{n+1}\setminus\{0\}$ with
\begin{align*}
 \sum_r\lambda_rH_r(z)\ \ge\ \sum_r\lambda_ry_r
 \qquad\text{for all }z\in\Omega_0,\ y\in(-\infty,\eps)^{n+1}.
\end{align*}
Letting $y_r\to-\infty$ shows $\lambda_r\ge0$; normalize
$\sum_r\lambda_r=1$ and let $y_r\uparrow\eps$ to get
$\sum_r\lambda_rH_r\ge\eps$ on $\Omega_0$. Since $\mathcal H$ is a
convex cone, $\sum_r\lambda_rH_r\in\mathcal H$ is the gain of a finite
strategy that guarantees $\eps>0$ for every stock path and every exercise of the sold options, i.e.\ $\eps\in\G\cap C_L^{>0}$, contradicting NSA.

There is therefore a finitely supported $\PP$ with $\E_{\PP}H_r<\eps$
for all $r$. The constraint on $D=L-c$ gives
$\E_{\PP}L<c+\eps\le c+1$, so $\PP\in K$ and the prescribed finite
collection of sets has nonempty intersection. By compactness of $K$ and the finite intersection property, choose $\PP\in\bigcap_{H,\eps}K_{H,\eps}$.
Letting $\eps\downarrow0$ for each $H$, we have \eqref{eq:joint-tests}.
Since $\PP\in K$, $\E_{\PP}L\le c+1$. By Lemma~\ref{lem:identification}, $X$ is a supermartingale under $\PP$,
and the model is calibrated to $E_0$ and $A_0$.
\end{proof}

\section{Global calibration through compactness in the weak adapted topology}\label{sec:compactness}

We now pass from finite submarkets to the whole market. For this we
use the space of filtered processes introduced in~\cite{BBP}. We recall the definitions and prove the
compactness and continuity properties needed here.
By~\cite[Lemma~3.9 and Theorem~3.10]{BBP}, each filtered process can
be realized on a Polish probability space without changing its
adapted-distance equivalence class. In particular, this preserves its
stock-price law and optimal-stopping values. Whenever we couple two
models, we use such Polish realizations. To every model we add the
deterministic initial value $X_0=x_0$ together with the trivial
$\sigma$-field $\F_0$.

\begin{definition}[Bicausal couplings and adapted distances]\label{def:aw}
Let
\[
\mathbb X=(\Omega^X,\F^X,(\F_t^X)_{t=0}^T,\PP^X,X),\qquad
\mathbb Y=(\Omega^Y,\F^Y,(\F_t^Y)_{t=0}^T,\PP^Y,Y)
\]
be filtered models. A coupling of $\mathbb X$ and $\mathbb Y$ is a probability
$\gamma$ on the product $\Omega^X\times\Omega^Y$ of their underlying
spaces, with marginals $\PP^X$ and $\PP^Y$. Let $\mathrm{pr}_X,\mathrm{pr}_Y$ be the
coordinate projections and put
$\mathcal J_t=\mathrm{pr}_X^{-1}(\F_t^X)\vee\mathrm{pr}_Y^{-1}(\F_t^Y)$.
The coupling is \emph{bicausal} if both pulled-back filtrations are
immersed in $(\mathcal J_t)$: for every bounded
$\F_T^X$-measurable $Z$ and every $t=0,\ldots,T$,
\begin{align}
 \E_\gamma[Z\circ\mathrm{pr}_X\mid\mathcal J_t]
    =\E_\gamma[Z\circ\mathrm{pr}_X\mid\mathrm{pr}_X^{-1}(\F_t^X)]
       \quad\gamma\text{-a.s.},
 \label{eq:bicausal}
\end{align}
and likewise with $X,Y$ interchanged.
Let
$\Pi_{\mathrm{bc}}(\mathbb X,\mathbb Y)$ denote the set of these couplings.
In the distance formulas below, $X,Y$ denote their pullbacks to the
product space. Set
\begin{align}
 \AW_1(\mathbb X,\mathbb Y)
    &=\inf_{\gamma\in\Pi_{\mathrm{bc}}(\mathbb X,\mathbb Y)}
          \E_\gamma\sum_{t=1}^T|X_t-Y_t|, \label{eq:aw-one}\\
 \AW_b(\mathbb X,\mathbb Y)
    &=\inf_{\gamma\in\Pi_{\mathrm{bc}}(\mathbb X,\mathbb Y)}
          \E_\gamma\sum_{t=1}^T\bigl(|X_t-Y_t|\wedge1\bigr),
 \label{eq:aw-bounded}
\end{align}
and note that $\AW_1(\mathbb X,\mathbb Y)$ may take the value $+\infty$.
\end{definition}
The bounded complete metric $d_b(u,v)=|u-v|\wedge1$ on $\Rp$
induces the usual topology. Applying~\cite[Theorem~3.10]{BBP}
with this state-space metric shows that the space of nonnegative
filtered processes, identified whenever their $\AW_b$-distance is
zero, is Polish. We denote this space by $\mathrm{FP}$. Write
$\Sc\subset\mathrm{FP}$ for the set of supermartingale models starting
from $x_0$, without option calibration. Every element of $\Sc$
satisfies $\E_{\PP}X_t\le x_0$, and in particular has integrable
coordinates.

\begin{lemma}\label{lem:compactness}
The set $\Sc$ is $\AW_b$-compact and the calibration
conditions in \eqref{eq:calibration} are closed for the adapted weak
topology.
\end{lemma}
\begin{proof}
We first prove relative compactness of $\Sc$, then show that it is
closed, and finally establish continuity of the calibration maps.
The filtered Prokhorov theorem~\cite[Theorem~5.1]{BBP} identifies
relative adapted compactness with relative compactness of the
stock-price laws in the corresponding ordinary Wasserstein topology.
For the bounded metric $d_b$, the latter is equivalent to tightness.
By Markov's inequality, we have
\begin{align}
 \sup_{\mathbb X\in\Sc}
 \PP\bigl(\max_{1\le t\le T}X_t>R\bigr)
 \le \frac{Tx_0}{R},\qquad R>0.
 \label{eq:uniform-tightness}
\end{align}
Consequently, $\Sc$ is relatively compact in the ambient space
$(\mathrm{FP},\AW_b)$.

To prove closedness in $\AW_b$, we first establish stability under
the stronger distance $\AW_1$ and then use truncation. Suppose
$\mathbb X^n\in\Sc$ and $\mathbb X^n\to\mathbb Y$ in $\AW_1$.
Choose bicausal couplings $\gamma_n$ whose costs tend to zero.
Their finite costs and the integrability of $X^n$ imply that the
coordinates of $Y$ are integrable. By
\eqref{eq:bicausal}, $X^n$ remains a supermartingale
under $\gamma_n$ with respect to the filtration
\[
 \bigl(\mathrm{pr}_{X^n}^{-1}(\F_t^{X^n})\vee\mathrm{pr}_Y^{-1}(\F_t^Y)\bigr)_{t=0}^T.
\] Thus, for each $t=0,\ldots,T-1$ and every
$\F_t^Y$-measurable $0\le h\le1$,
\begin{align}
 \E_{\PP^Y}[h(Y_{t+1}-Y_t)]
   \le \E_{\gamma_n}\bigl[|Y_{t+1}-X^n_{t+1}|+|Y_t-X^n_t|\bigr]
   \longrightarrow0. \label{eq:supermartingale-stability}
\end{align}
Since the left side does not depend on $n$, it is nonpositive.
As $h$ was arbitrary, $Y$ is a supermartingale. For $t=0$, where
$\F_0^Y$ is trivial and $Y_0=x_0$, the inequality reads
$\E_{\PP^Y}Y_1\le x_0$.

Now suppose $\mathbb X^n\in\Sc$ converges to
$\mathbb X\in\mathrm{FP}$ in $\AW_b$. Integrability of $X$ is
not assumed at this point. For $r\ge\max\{1,x_0\}$, we replace each
process $X$ by $X\wedge r$ but keep the filtration. Since bicausality
involves only the filtrations, every bicausal coupling of the original
models is also a bicausal coupling of the truncated ones. Increasing
concave truncation
preserves supermartingales by conditional Jensen, and
\begin{align}
 \AW_1(\mathbb X^n\wedge r,\mathbb X\wedge r)
   \le r\AW_b(\mathbb X^n,\mathbb X). \label{eq:truncation}
\end{align}
The inequality follows from
$|(u\wedge r)-(v\wedge r)|\le r(|u-v|\wedge1)$ on $\Rp$.
The $\AW_1$-stability just proved therefore makes $X\wedge r$ a
supermartingale. Letting $r\uparrow\infty$ in $\E[X_t\wedge r]\le x_0$
gives $\E X_t\le x_0$, so $X$ is integrable. Conditional monotone
convergence in the supermartingale inequalities then shows that $X$
itself is a supermartingale. Thus $\Sc$ is closed, and its relative
compactness proves compactness.

It remains to prove that calibration is preserved under limits.
Convergence in $\AW_b$ implies weak convergence of the stock-price
laws. Hence $\mathbb X\mapsto\E_{\PP}f^e(X)$ is continuous
for every $f^e\in C_b(\X)$.
For American options, let $g=(g_t)_{t\le m}$ be a bounded continuous
reward process and write $V_g$ for its optimal-stopping value, with
exercise dates $1,\ldots,m$. The models being compared may have
different filtrations. We can use a bicausal coupling $\gamma$ of
$\mathbb X$ and $\mathbb Y$ to place both stopping problems in the
same joined filtration without changing their values.
To see this, form the Snell envelope of
$g_t(X_{\le t})$, i.e.\ $Z_m=g_m(X_{\le m})$ and
$Z_t=\max\{g_t(X_{\le t}),\E[Z_{t+1}\mid\F_t]\}$ for $t<m$. After pulling
this envelope back to the product space, \eqref{eq:bicausal} shows
that its recursion is unchanged when conditioning on $\mathcal J_t$.
It is therefore also the Snell envelope in the joined filtration,
and the enlarged stopping problem has the same value. The same
argument applies to $\mathbb Y$. The two values can therefore be
computed by taking suprema over the same $(\mathcal J_t)$-stopping
times. Comparing the rewards at each such stopping time gives
\begin{align}
 |V_g(\mathbb X)-V_g(\mathbb Y)|
    \le \E_\gamma\max_{1\le t\le m}
       |g_t(X_{\le t})-g_t(Y_{\le t})|.
 \label{eq:stopping-stability}
\end{align}
We now show that the right side tends to zero along suitable couplings
whenever the models converge. Suppose $\mathbb X^n\to\mathbb X$ in
$\AW_b$, and choose $\gamma_n$ so that
$\eps_n=\E_{\gamma_n}\sum_t d_b(X_t^n,X_t)\to0$.
Put $M=\max_{t\le m}\|g_t\|_\infty$ and $K_R=[0,R]^T$.
On $K_R$, let $\omega_R(\delta)$ be the maximum of the moduli
of continuity of the finitely many rewards, measured in the
supremum norm on paths. Then, for $0<\delta<1$,
\begin{align}
 &\E_{\gamma_n}\max_{t\le m}
       |g_t(X^n_{\le t})-g_t(X_{\le t})| \notag\\
 &\quad\le\omega_R(\delta)
  +2M\left(\PP^{X^n}(X^n\notin K_R)
           +\PP^X(X\notin K_R)+\frac{\eps_n}{\delta}\right).
 \label{eq:stopping-continuity-bound}
\end{align}
On the event that both paths lie in $K_R$ and their supremum distance
is at most $\delta$, their rewards differ by at most
$\omega_R(\delta)$. On the complement the difference is at most
$2M$. A union bound and Markov's inequality give
\eqref{eq:stopping-continuity-bound}.
The stock-price laws converge weakly and hence are uniformly tight.
Letting first $n\to\infty$,
then $\delta\downarrow0$ and finally $R\uparrow\infty$ proves
continuity of $V_g$; compare~\cite[Proposition~6.1(i)]{BBP}.
Each condition in \eqref{eq:calibration} is therefore the inverse
image of $\{0\}$ under a continuous map, and is closed.
\end{proof}

\begin{proof}[Proof of Theorem~\ref{thm:ftap}: Strong Arbitrage]
Assume NSA. We construct a calibrated supermartingale model by applying the
finite intersection property in the compact set $\Sc$. For each
contract, let
$C_e=\{\mathbb X\in\Sc:\E_{\PP}[f^e(X)]=0\}$ and
$C_a=\{\mathbb X\in\Sc:V^a(\mathbb X)=0\}$.
Every finite submarket also satisfies NSA, so
by Proposition~\ref{prop:finite-existence}, there is a model in every finite
intersection of these sets. By Lemma~\ref{lem:compactness}, the sets are closed in the compact set $\Sc$. Therefore
$\bigcap_{e\in\Eu}C_e\cap\bigcap_{a\in\Am}C_a\ne\varnothing$,
even for arbitrary index sets, giving calibration to the whole market.

Conversely, suppose a calibrated supermartingale model exists and let
$\pi$ be its law. By Lemma~\ref{lem:necessity}, $\pi$ is a separating
measure for $\G_b$. A Strong Arbitrage would give an everywhere
positive $F\in\G$. Such an $F$ belongs to $\G_b$ and satisfies
$\pi(F)>0$, contradicting separation. Hence NSA holds.
\end{proof}

\paragraph{Loss of first moments.}
The preceding compactness argument uses the bounded distance $\AW_b$.
This allows first moments to decrease in the limit, which explains
why it produces a supermartingale model. Indeed, by the filtered
Prokhorov theorem~\cite[Theorem~5.1]{BBP}, a set of filtered processes
is relatively $\AW_1$-compact if and only if its stock-price laws are
tight and have uniformly integrable first moments. On $\Sc$ the first
moments are bounded, $\E X_t\le x_0$, but they need not be uniformly
integrable; thus $\Sc$ is $\AW_b$-compact but need not be $\AW_1$-compact.
In the following example, we show
both this loss of moments and the failure of first-moment bounds to
give $\AW_1$-compactness. Let $x_0=1$ and
$X_1^n=\cdots=X_T^n=Z_n$, where $\PP(Z_n=n)=1/n$ and
$\PP(Z_n=0)=1-1/n$. With their natural filtrations these are martingales,
since $\E Z_n=1$ and all later increments vanish. Let $X_0=1$ and
$X_t=0$ for $t\ge1$, with the trivial filtration.

Coupling $\mathbb X^n$ to this deterministic process is bicausal:
the trivial filtration adds no information. The bounded cost is $T$
on $\{Z_n=n\}$ and zero otherwise. For the unbounded cost, every
coupling has expected cost $\sum_{t=1}^T\E|Z_n|=T$. Thus
\begin{align}
 \AW_b(\mathbb X^n,\mathbb X)&\le T/n\longrightarrow0,
 &\AW_1(\mathbb X^n,\mathbb X)&=T. \label{eq:moment-loss}
\end{align}
The limit is a supermartingale whose terminal mean is zero, although
every approximating terminal mean equals one. The family $(Z_n)$ is
bounded in $L^1$ but not uniformly integrable, which is exactly what
prevents $\AW_1$-convergence.

\section{Prescribed laws and the martingale criterion}\label{sec:weak}

\begin{proof}[Proof of Theorem~\ref{thm:law}]
Necessity in both assertions follows from Lemma~\ref{lem:necessity}. We first
prove sufficiency for supermartingale models. Fix $\pi\in\Pc_1(\X)$
that is a separating measure for $\G_b$. We construct a calibrated model with this
law by adjoining the European contracts $h-\pi(h)$, for every
$h\in C_b(\X)$. Every model calibrated to these added contracts has stock-price law $\pi$.

We first show that the enlarged market satisfies NSA. Otherwise an
everywhere positive $F\in C_L$ would satisfy
$F\le\underline G^\theta+h-\pi(h)$
for an original-market strategy $\theta$ and some
$h\in C_b(\X)$: a finite linear combination of the added claims
is again of the form $h-\pi(h)$. Since $F>0$ and $h$ is
bounded, $F-h+\pi(h)$ is bounded below and belongs to $\G_b$.
Its $\pi$-integral is $\pi(F)>0$, contradicting the separating property.
The enlarged market therefore satisfies NSA, so it admits a calibrated
supermartingale model by Theorem~\ref{thm:ftap}. Its law
agrees with $\pi$ on every
$h\in C_b(\X)$, and is therefore $\pi$.

Now suppose that $\pi$ is a separating measure for the full cone $\G$.
Since $\G_b\subset\G$, $\pi$ is also a separating measure for $\G_b$.
We can therefore use the calibrated supermartingale model with law $\pi$
constructed above. Since
$x_0-x_T\in\G$, we have $\pi(x_0-x_T)\le0$ and hence $\E X_T\ge x_0$.
Since $x_0\ge\E X_1\ge\cdots\ge\E X_T$, all these
expectations equal $x_0$. Each difference
$X_t-\E[X_{t+1}\mid\F_t]$ is nonnegative and has expectation zero,
hence vanishes almost surely. The model is a martingale with the same
law and calibration.
\end{proof}

The passage from increasing closure to a countably additive measure
uses the following consequence of Delbaen's representation theorem
for monetary utility functions on $C_b(\X)$~\cite{Delbaen}.

\begin{lemma}\label{lem:delbaen}
Let $K\subset C_b(\X)$ be a downward-closed convex cone, increasingly
closed in $C_b(\X)$ (i.e.\ $h_n\in K$ and $h_n\uparrow h\in C_b(\X)$ imply $h\in K$), with $1\notin K$. Then there is a Borel probability
$\rho$ such that $\rho(k)\le0$ for every $k\in K$.
\end{lemma}
\begin{proof}
We associate a monetary utility function with $K$, i.e.\ a function $u\colon C_b(\X)\to\R$ that is monotone ($h\le h'$ implies $u(h)\le u(h')$), concave, cash additive ($u(h+c)=u(h)+c$ for constants $c\in\R$) and continuous from above ($h_n\downarrow h$ implies $u(h_n)\downarrow u(h)$), then use its
representation by probabilities to obtain the desired measure.
First we check the closure and continuity properties required for this
representation. If $k_n\in K$ and $k_n\to k$ uniformly, pass to
a subsequence with $\|k_n-k\|_\infty\le2^{-n}$. Since $k-2^{-n}\le k_n$ and $K$ is downward-closed, $k-2^{-n}\in K$
for each $n$. Since $k-2^{-n}\uparrow k\in C_b(\X)$ and $K$ is increasingly closed,
$k\in K$.
Thus $K$ is uniformly closed. Define
\begin{align}
 u(h)=\max\{a\in\R:a-h\in K\},\qquad\text{for all }h\in C_b(\X).
 \label{eq:utility}
\end{align}
The set in \eqref{eq:utility} is nonempty, since
$-\|h\|_\infty-h\le0$ belongs to $K$. It is bounded above by
$\|h\|_\infty$: if $a>\|h\|_\infty$ and $a-h\in K$,
downward closure and positive scaling would imply $1\in K$.
Uniform closedness then gives the maximum and the bounds
$-\|h\|_\infty\le u(h)\le\|h\|_\infty$. The cone properties make
$u$ monotone, concave, positively homogeneous and cash additive,
with $u(0)=0$. To check continuity from above, let $h_n\downarrow h$
in $C_b(\X)$ and put $a=\lim_n u(h_n)$. By monotonicity,
$a\ge u(h)$. Since $a\le u(h_n)$, downward closure gives
$a-h_n\in K$. These functions increase to $a-h$, and since $K$ is increasingly closed,
$a-h\in K$. Hence $a\le u(h)$. Consequently
$u(h_n)\downarrow u(h)$.
By Delbaen's representation theorem~\cite[Theorem~1]{Delbaen}
on the Polish space $\X$, there is a nonempty
family $S_0$ of Borel probabilities with
$u(h)=\inf_{\rho\in S_0}\rho(h)$.
Choose any $\rho\in S_0$. For $k\in K$, taking $a=0$ in \eqref{eq:utility}, we obtain
$u(-k)\ge0$, hence $\rho(k)\le0$.
\end{proof}

\begin{proof}[Proof of Theorem~\ref{thm:ftap}: Weak Arbitrage]
Assume NWA. We will construct a probability in $\Pc_1(\X)$ that is a
separating measure for $\G$, and then apply Theorem~\ref{thm:law}.
Put $\mathcal C=\G^{\upcl}$. To apply Lemma~\ref{lem:delbaen}, we
first check that $\mathcal C$ is a downward-closed convex cone.
For fixed $H\in C_L$, $H\ge0$,
the set $\{F\in C_L:F-H\in\mathcal C\}$ is increasingly closed
and contains $\G$, so contains $\mathcal C$. This proves downward
closure; the same preimage argument proves stability under positive
scaling. For addition, fix $G\in\G$. The set
$\{F:F+G\in\mathcal C\}$ is increasingly closed and contains
$\G$, hence contains $\mathcal C$. Thus $F+G\in\mathcal C$ for
every $F\in\mathcal C$ and $G\in\G$. For fixed $F\in\mathcal C$,
the increasingly closed set $\{H:F+H\in\mathcal C\}$ therefore
contains $\G$, hence also $\mathcal C$. This proves closure under
addition.

Division by $L$ is an order-preserving bijection from $C_L$ to
$C_b(\X)$, preserving increasing limits. Thus
$K=\{F/L:F\in\mathcal C\}$ is a downward-closed, increasingly
closed convex cone. Under NWA it excludes $1$, since otherwise
$L\in\mathcal C$ would be everywhere positive.
By Lemma~\ref{lem:delbaen}, there is a separating measure $\rho$ for $K$.
We next undo the division by $L$ while ensuring that the resulting
probability has a finite first moment. Recall $c=1+Tx_0$ and $D=L-c$.
Since $D$ and $-D$ belong to $\G$, both $D/L$ and $-D/L$ belong to $K$.
It follows that
$\rho(1-c/L)=0$, or equivalently $c\rho(1/L)=1$.
The measure $\pi(dx)=cL(x)^{-1}\rho(dx)$ is therefore a
probability. Moreover,
\begin{align}
 \pi(\X)&=c\rho(1/L)=1,
 &\pi(L)&=c\rho(1)=c,
 &\pi(F)&=c\rho(F/L)\le0\quad\text{for all }F\in\mathcal C.
 \label{eq:change-measure}
\end{align}
In particular, $\pi(L)<\infty$ and $\pi(F)\le0$ for all
$F\in\G\subset\mathcal C$. Thus $\pi$ is the law of a calibrated
martingale model by \eqref{eq:mart-law}.

Conversely, fix a calibrated martingale model and denote its law by
$\pi$. By Lemma~\ref{lem:necessity}, $\pi(F)\le0$ for every $F\in\G$. The set $\{F\in C_L:\pi(F)\le0\}$ is closed under increasing pointwise
limits, by monotone convergence after subtracting the first term.
It therefore contains $\mathcal C$ and excludes every everywhere
positive function. Thus NWA holds.
\end{proof}

\paragraph{NSA does not imply NWA.} The two conditions differ
already in a market with a single European contract. To see this, let $x_0=1$ and
consider a put with maturity $1$, strike $1$ and quoted price $1$; its
centered payoff is $f(x)=(1-x_1)_+-1=-(x_1\wedge1)$.
\begin{itemize}
 \item NSA holds: $X_0=1$, $X_t=0$ for $t\ge1$ is a calibrated
 supermartingale.
 \item NWA fails: for each $n\ge1$, we sell $n$ puts and short one share from time $0$ to $1$. The gain is $H_n(x)=1-x_1+n(x_1\wedge1)$, and
 $F_n:=1\wedge H_n=1-(x_1-n)_+\in\G$ satisfies $F_n\uparrow1$. Hence
 $1\in\G^{\upcl}$.
\end{itemize}
Consistently, calibration requires $\E(1-X_1)_+=1$, hence $X_1=0$ a.s.,
which is impossible for a martingale with $X_0=1$.

\section*{Funding}
BA gratefully acknowledges financial support
from the Swiss National Science Foundation (SNSF) through the Grant 200021E\_232417.
MB gratefully acknowledges financial support
from FWF through P34743, P35197, and FW506064 and from OeNB through AB1898311.


\begin{thebibliography}{99}

\bibitem{ABKP}
B.~Acciaio, M.~Beiglb\"ock, E.~Kolosov and G.~Pammer.
Strassen's theorem for biased convex order.
\href{https://arxiv.org/abs/2509.13041}{arXiv:2509.13041} (2025).

\bibitem{ABKP2}
B.~Acciaio, M.~Beiglb\"ock, E.~Kolosov and G.~Pammer.
Model-free calibration to European and American puts.
In preparation.

\bibitem{ABPS}
B.~Acciaio, M.~Beiglb\"ock, F.~Penkner and W.~Schachermayer.
A model-free version of the fundamental theorem of asset pricing and
the super-replication theorem.
\emph{Mathematical Finance} \textbf{26} (2016), 233--251.

\bibitem{ADOT}
A.~Aksamit, S.~Deng, J.~Ob{\l}\'oj and X.~Tan.
The robust pricing--hedging duality for American options in discrete time
financial markets.
\emph{Mathematical Finance} \textbf{29} (2019), 861--897.

\bibitem{BBP}
D.~Bartl, M.~Beiglb\"ock and G.~Pammer.
The Wasserstein space of stochastic processes.
\emph{Journal of the European Mathematical Society} \textbf{28}
(2026), 393--454.

\bibitem{BHZ}
E.~Bayraktar, Y.-J.~Huang and Z.~Zhou.
On hedging American options under model uncertainty.
\emph{SIAM Journal on Financial Mathematics} \textbf{6} (2015), 425--447.

\bibitem{BZ2016}
E.~Bayraktar and Z.~Zhou.
Arbitrage, hedging and utility maximization using semi-static trading
strategies with American options.
\emph{Annals of Applied Probability} \textbf{26} (2016), 3531--3558.

\bibitem{BZ2017}
E.~Bayraktar and Z.~Zhou.
Super-hedging American options with semi-static trading strategies under
model uncertainty.
\emph{International Journal of Theoretical and Applied Finance}
\textbf{20} (2017), 1750036.

\bibitem{BZ}
E.~Bayraktar and Z.~Zhou.
No-arbitrage and hedging with liquid American options.
\emph{Mathematics of Operations Research} \textbf{44}
(2019), 468--486.

\bibitem{BN}
B.~Bouchard and M.~Nutz.
Arbitrage and duality in nondominated discrete-time models.
\emph{Annals of Applied Probability} \textbf{25}
(2015), 823--859.

\bibitem{BFHMO}
M.~Burzoni, M.~Frittelli, Z.~Hou, M.~Maggis and J.~Ob{\l}\'oj.
Pointwise arbitrage pricing theory in discrete time.
\emph{Mathematics of Operations Research} \textbf{44} (2019), 1034--1057.

\bibitem{CM}
P.~Carr and D.~B.~Madan.
A note on sufficient conditions for no arbitrage.
\emph{Finance Research Letters} \textbf{2} (2005), 125--130.

\bibitem{CKT}
P.~Cheridito, M.~Kupper and L.~Tangpi.
Duality formulas for robust pricing and hedging in discrete time.
\emph{SIAM Journal on Financial Mathematics} \textbf{8} (2017), 738--765.

\bibitem{C}
L.~Cousot.
Conditions on option prices for absence of arbitrage and exact calibration.
\emph{Journal of Banking \& Finance} \textbf{31} (2007), 3377--3397.

\bibitem{CH}
A.~M.~G.~Cox and C.~Hoeggerl.
Model-independent no-arbitrage conditions on American put options.
\emph{Mathematical Finance} \textbf{26} (2016), 431--458.

\bibitem{CHO}
A.~M.~G.~Cox, Z.~Hou and J.~Ob{\l}\'oj.
Robust pricing and hedging under trading restrictions and the emergence of local martingale models.
\emph{Finance and Stochastics} \textbf{20} (2016), 669--704.

\bibitem{CO}
A.~M.~G.~Cox and J.~Ob{\l}\'oj.
Robust pricing and hedging of double no-touch options.
\emph{Finance and Stochastics} \textbf{15} (2011), 573--605.

\bibitem{DMW}
R.~C.~Dalang, A.~Morton and W.~Willinger.
Equivalent martingale measures and no-arbitrage in stochastic securities
market models.
\emph{Stochastics and Stochastic Reports} \textbf{29}
(1990), 185--201.

\bibitem{DH}
M.~H.~A.~Davis and D.~G.~Hobson.
The range of traded option prices.
\emph{Mathematical Finance} \textbf{17} (2007), 1--14.

\bibitem{Delbaen}
F.~Delbaen.
Monetary utility functions on $C_b(X)$ spaces.
\emph{International Journal of Theoretical and Applied Finance}
\textbf{27} (2024), 2350033.
Author preprint: \href{https://arxiv.org/abs/2209.08137}{arXiv:2209.08137}.

\bibitem{FH}
A.~Fahim and Y.-J.~Huang.
Model-independent superhedging under portfolio constraints.
\emph{Finance and Stochastics} \textbf{20} (2016), 51--81.

\bibitem{FS}
H.~F\"ollmer and A.~Schied.
\emph{Stochastic Finance: An Introduction in Discrete Time}.
Second revised and extended edition.
De Gruyter Studies in Mathematics \textbf{27}.
Walter de Gruyter, Berlin, 2004.

\bibitem{GG}
S.~Gerhold and I.~C.~G\"ul\"um.
Consistency of option prices under bid--ask spreads.
\emph{Mathematical Finance} \textbf{30} (2020), 377--402.

\bibitem{HK}
J.~M.~Harrison and D.~M.~Kreps.
Martingales and arbitrage in multiperiod securities markets.
\emph{Journal of Economic Theory} \textbf{20} (1979), 381--408.

\bibitem{HP}
J.~M.~Harrison and S.~R.~Pliska.
Martingales and stochastic integrals in the theory of continuous trading.
\emph{Stochastic Processes and their Applications} \textbf{11} (1981),
215--260.

\bibitem{HN}
D.~Hobson and A.~Neuberger.
Model uncertainty and the pricing of American options.
\emph{Finance and Stochastics} \textbf{21} (2017), 285--329.

\bibitem{HNnote}
D.~Hobson and A.~Neuberger.
More on hedging American options under model uncertainty.
Preprint (2016), \href{https://arxiv.org/abs/1604.02274}{arXiv:1604.02274}.

\bibitem{HNor}
D.~Hobson and D.~Norgilas.
Robust bounds for the American put.
\emph{Finance and Stochastics} \textbf{23} (2019), 359--395.

\bibitem{OW}
J.~Ob{\l}\'oj and J.~Wiesel.
A unified framework for robust modelling of financial markets in discrete time.
\emph{Finance and Stochastics} \textbf{25} (2021), 427--468.

\end{thebibliography}
\end{document}